%% file: main.tex
\documentclass[sigconf,nonacm]{acmart}

\usepackage{amsmath}
\usepackage{graphicx}
\usepackage{booktabs}
\usepackage{subcaption}
\usepackage{multirow}
\usepackage{todonotes}
\usepackage{algorithm}
\usepackage{booktabs}
\usepackage{multirow}
\usepackage[noend]{algpseudocode}

\input{setup}

\title{dLLMSlice: Elastic SM Partitioning and
Layer-Preemptible Refresh for Diffusion LLM Serving}

\newcommand{\sys}{\textsc{dLLMSlice}}

\setcopyright{none}
\input{authors}

\begin{document}
\raggedbottom
\input{sections/0-abstract}



\maketitle

\input{sections/1-introduction}
\input{sections/2-background}

\input{sections/3-motivation}

\input{sections/4-systemDesign}
\input{sections/5-implementation}
\input{sections/6-evaluation}
\input{sections/7-related-work}
\input{sections/8-limitation}
\input{sections/9-conclusion}

\bibliographystyle{ACM-Reference-Format}
\bibliography{refs}
\end{document}

%% file: setup.tex
\usepackage[dvipsnames]{xcolor}
\usepackage{pifont}

\providecommand{\cnum}[1]{\ding{\numexpr181+#1\relax}}

%% file: authors.tex
\author{Mona Moghadampanah, Adib Rezaei Shahmirzadi,
        Farhana Amin, Dimitrios S. Nikolopoulos}

\affiliation{%
  \institution{Virginia Tech}
  \city{Blacksburg}
  \state{Virginia}
  \country{USA}
}

\email{{monamp,adibzi,afarhana,dsn}@vt.edu}

%% file: sections/0-abstract.tex
\begin{abstract}
Diffusion large language models (dLLMs) generate text through
iterative token refinement. With block-wise key--value (KV)
caching, dLLM inference repeatedly alternates between expensive
full-context Refresh operations and lightweight Reuse steps.
Existing serving systems share a graphics processing unit (GPU)
temporally between these phases, causing Reuse steps to stall
behind long-running Refreshes. Spatially separating the phases
mitigates this blocking, but non-preemptible Refresh execution
limits idle resource reclamation and delays higher-priority
Refreshes. We present \sys{}, a serving system that enables
elastic spatial sharing of a GPU between Refresh and Reuse.
Its key mechanism, LayerRefresh, executes a Refresh one
Transformer layer at a time, allowing a running Refresh
to be preempted or change its streaming multiprocessor (SM)
allocation without recomputing completed layers. This
enables either phase to reclaim the SMs of an idle phase.
A work-aware scheduler prioritizes Refreshes by estimated
remaining work across output blocks, with wait-based
priority promotion. We evaluate \sys{} with LLaDA-8B and
Dream-7B across three workloads on an NVIDIA A100, and
with LLaDA-8B on an L40S. At an 80\% latency service-level
objective (SLO) attainment target, \sys{} increases serving
capacity over Sangam by 7--30\% on the A100 and 5--30\%
on the L40S, and by up to 30\% over work-aware Sangam. Under high load, \sys{} improves goodput by 15--45\%
over Sangam on the A100, with tail-latency increases
of at most 3\% on two workloads and up to 19\% on
the long-context summarization workload, reducible
by tuning the priority promotion threshold. These performance gains are achieved without additional
approximations, with layer-granular execution introducing
at most 0.2\% overhead in isolated Refresh measurements
and producing bitwise-identical logits in our verification
runs. By increasing serving capacity per GPU, \sys{}
can reduce the number of GPUs required by high-performance
computing (HPC) facilities by up to 23\% compared with
Sangam, assuming linear scaling across independent
serving replicas.
\end{abstract}

%% file: sections/1-introduction.tex
\section{Introduction}
\label{sec:intro}

\begin{figure}[t]
    \centering
    \includegraphics[width=\linewidth]{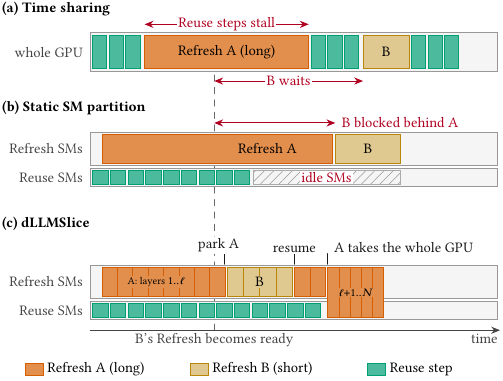}
    \caption{Serving a long Refresh (A), a shorter Refresh
    (B) that becomes ready later, and a batch of Reuse
    steps. (a) Temporal sharing delays Reuse execution.
    (b) Static SM partitioning isolates Reuse but leaves
    idle resources and blocks B behind A.
    (c) \sys{} preempts A at a Transformer-layer
    boundary to execute B and allows A to reclaim
    idle SMs upon resumption.}
    \Description{Three timelines comparing temporal GPU
    sharing, static SM partitioning, and dLLMSlice.}
    \label{fig:teaser}
\end{figure}

Diffusion large language models (dLLMs) are emerging
as an alternative to autoregressive (AR) language
models. Rather than generating one token at a time,
dLLMs iteratively refine masked tokens and can commit
multiple tokens in a single forward pass~\cite{nie2025largelanguagediffusionmodels,ye2025dream}.
Recent inference techniques use block-wise key--value
(KV) caching to reduce the cost of repeated full-context
computation~\cite{wu2026fast,ma2025dkv}.
Under this approach, generation alternates between
expensive \emph{Refresh} operations, which recompute
the KV cache over the full context, and lightweight
\emph{Reuse} steps, which process the active output
block using cached states.

Efficiently serving concurrent requests under this
execution pattern presents a resource-management
challenge.
Unlike AR prefill, which typically occurs once per
request, Refresh recurs at every output-block
boundary.
Consequently, Refresh operations and Reuse steps
from different requests compete for graphics
processing unit (GPU) resources throughout generation.
Existing dLLM serving systems, including
Sangam~\cite{kedia2026sangam} and
dLLM-Serve~\cite{fan2026dllm}, coordinate these phases
through shared serving iterations.
When a Refresh executes alongside Reuse steps,
the Reuse requests cannot advance until the full
iteration completes.
In our measurements, mixed iterations take
237.6\,ms at the median, compared with 16.5\,ms
for Reuse-only iterations, a slowdown of approximately
14$\times$.
Restricting Refresh admission reduces Reuse stalls
but increases Refresh waiting time, leaving the
underlying interference unresolved
(\S\ref{sec:motivation:interference}).

Separating Refresh and Reuse execution provides an
alternative to temporal sharing. Disaggregating the
phases onto separate GPUs~\cite{patel2024splitwise,zhong2024distserve,kedia2026sangam}
avoids competition for GPU compute resources but,
unlike AR serving, requires repeated inter-GPU KV-cache
transfers within each multi-block request.
Refresh and Reuse can instead execute concurrently
on disjoint subsets of a single GPU's streaming
multiprocessors (SMs).
Our measurements show that Reuse can make independent
progress using a small fraction of the GPU's SMs
while preserving most of the Refresh execution rate
(\S\ref{sec:motivation:spatial}), although the two
phases still interfere through shared resources.
However, static SM partitioning prevents a running
Refresh from reclaiming SMs reserved for an idle Reuse
phase, while atomic Refresh execution leaves shorter
Refreshes blocked behind longer ones. These limitations can increase Refresh execution and
queueing delays despite independent Reuse progress
(Figure~\ref{fig:teaser}(a)--(b)).

Spatial GPU sharing and layer-granular execution
have been explored in AR serving~\cite{lin2026bullet,liao2026laser,chen2026muxwise}.
Cached dLLM inference, however, changes both the
execution granularity and the scope of scheduling
decisions.
Bidirectional attention prevents a full-context
Refresh from being divided into independently
executable token chunks, making Transformer-layer
boundaries natural preemption points.
The hidden states produced at a layer boundary
allow execution to resume without recomputing
completed layers.
Moreover, because Refresh recurs across output
blocks, resource allocation and scheduling decisions
affect not only the current Refresh but also a
request's progress toward subsequent blocks.
Scheduling based solely on the cost of the current
Refresh can therefore overlook the request's remaining
generation work.

Building on these observations, we present \sys{},
a serving system that combines elastic SM partitioning
with layer-granular Refresh execution
(Figure~\ref{fig:teaser}(c)).
\sys{} assigns disjoint SM partitions to Refresh
and Reuse when both phases are active and allows
either phase to reclaim idle SMs.
Its LayerRefresh mechanism executes Refresh one
Transformer layer at a time, enabling preemption
and SM reallocation without recomputing completed
work.
A work-aware scheduler prioritizes Refreshes using
estimated remaining work derived from the prompt
length and maximum generation budget, with wait-based
priority promotion to mitigate starvation.
Together, these mechanisms coordinate GPU resource
allocation and request progress throughout the
recurring Refresh--Reuse execution.

We implement \sys{} on top of Sangam using CUDA Green
Contexts and evaluate it with LLaDA-8B and Dream-7B
across three serving workloads on an NVIDIA A100.
At an 80\% service-level objective (SLO) attainment
target, \sys{} increases serving capacity by 7--30\%
compared with Sangam, based on three-seed averages.
Under high load, it improves goodput by 15--45\%
and reduces median end-to-end latency by 12--31\%.
On an NVIDIA L40S, \sys{} increases serving capacity
by 5--30\% and goodput by 10--39\% for LLaDA-8B.
Layer-granular execution takes within 0.2\% of the
uninterrupted Refresh execution time in isolated
measurements and preserves bitwise-identical
Refresh logits in our verification runs.

The increase in serving capacity per GPU is particularly
relevant to high-performance computing (HPC) facilities,
where LLM inference shares accelerator resources with
scientific computing workloads~\cite{amin2026serving}.
Under linear scaling across independent serving replicas,
an Azure-like workload~\cite{stojkovic2025dynamollm}
of 10\,req/s requires 15 A100 GPUs with Sangam but
only 11 with \sys{} for LLaDA-8B at the same SLO
attainment target. Similarly, the capacity gains
on long-context workloads imply 7--12\% fewer GPUs,
leaving more accelerator resources available for
scientific computing.

The main contributions of this work are summarized as
follows:
\begin{itemize}
    \item We characterize Refresh--Reuse interference
    in cached dLLM serving and identify the
    limitations of temporal sharing and static
    SM partitioning (\S\ref{sec:motivation}).

    \item We design \emph{LayerRefresh}, which enables
    layer-granular preemption and SM reallocation
    for recurring Refresh operations, and integrate
    it into \sys{} with elastic SM partitioning
    and work-aware Refresh scheduling
    (\S\ref{sec:design}).

\item We implement and evaluate \sys{} across two dLLMs
and three workloads on an A100, and extend the evaluation
to LLaDA-8B on an L40S, quantifying serving capacity,
design contributions, performance trade-offs, and
execution overhead.
\end{itemize}

%% file: sections/2-background.tex
\section{Background}
\label{sec:background}

\subsection{Cached dLLM Inference}

AR language models generate tokens sequentially under
causal attention. Masked dLLMs, in contrast,
initialize a response canvas of $G$ masked positions following a prompt
of $P$ tokens and iteratively denoise it. Each denoising step performs a
Transformer forward pass, predicts the masked positions, and may commit
multiple output tokens in parallel~\cite{nie2025largelanguagediffusionmodels}. Because dLLMs use
bidirectional attention over the evolving sequence, committing a token
can change the KV activations of other positions.
Consequently, the exact KV-cache reuse used during AR decoding does not
directly apply to dLLMs, and an uncached dLLM recomputes all positions
at every denoising step.

Recent inference methods reduce this repeated computation through
approximate KV caching~\cite{wu2026fast}. In block-wise cached
inference, the response canvas is divided into blocks of $b$ positions,
which are denoised sequentially. Under DualCache-style
caching~\cite{wu2026fast}, which caches both the prefix and the masked
suffix, the first denoising step of each block recomputes the KV cache
over the full sequence of length $L=P+G$. Subsequent steps compute
only the positions of the active block while reusing cached KV states
from positions outside that block, including the prompt, completed
blocks, and future masked blocks~\cite{wu2026fast,kedia2026sangam}.

\begin{figure}[t]
    \centering
    \includegraphics[width=\linewidth]{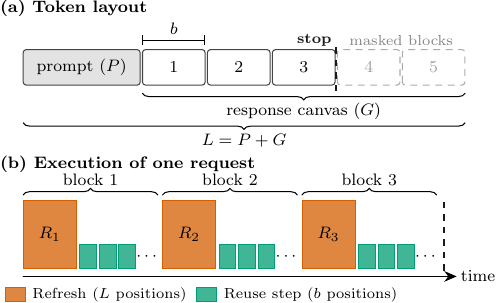}
    \caption{Block-wise cached dLLM inference.
    (a) A request consists of a prompt of $P$ tokens and a
    response canvas of $G$ positions, partitioned into blocks
    of size $b$.
    (b) Each processed block begins with a full-context Refresh,
    followed by Reuse steps that compute the active block using
    cached KV states from other positions.}
    \Description{A request made of a prompt and a response canvas split into blocks, and the sequence of one Refresh followed by Reuse steps for each block.}
    \label{fig:refresh_reuse}
\end{figure}

We refer to the first, cache-recomputing step of each block as a
\emph{Refresh} and each subsequent cache-reusing step as a
\emph{Reuse} step~\cite{fan2026dllm}. A request may finish before
reaching the end of its canvas; the remaining blocks are then never
denoised, yet under DualCache-style caching every Refresh still covers
the full context $L$, including these masked
blocks~\cite{kedia2026sangam}. As generation advances through response
blocks, a request repeatedly alternates between Refresh and Reuse, as
illustrated in Figure~\ref{fig:refresh_reuse}.

\subsection{Online Serving of Cached dLLMs}
Online serving systems process dynamically arriving
requests with different prompt lengths and generation
budgets. Each request's maximum generation budget
(\texttt{max\_tokens}) determines its response canvas.
Continuous batching~\cite{yu2022orca,fan2026dllm}
admits new requests and removes completed ones at
iteration boundaries.

Requests progress independently through their response
blocks and may reach block boundaries at different times.
Consequently, the serving runtime must coordinate waiting
Refresh operations and active Reuse batches on the same
GPU~\cite{kedia2026sangam}.

Refresh is typically compute-intensive, whereas Reuse is
more sensitive to memory bandwidth due to its accesses
to cached KV states~\cite{fan2026dllm}. These different
execution characteristics complicate resource allocation
when both phases share a GPU.

\subsection{Scheduling in Existing dLLM Serving Systems}

Existing cached dLLM serving systems coordinate whole
Refresh operations and Reuse steps at iteration boundaries.
Sangam prioritizes in-flight Reuse work and admits waiting
Refreshes when its per-iteration token budget $\tau$,
together with unused budget accumulated from earlier
iterations, is sufficient~\cite{kedia2026sangam}.
dLLM-Serve packs Refresh and Reuse work into mixed batches
under a query-token budget~\cite{fan2026dllm}.
In these systems, an admitted Refresh remains a full-model
scheduling unit. Their schedulers control phase admission
and batch composition without explicitly assigning
disjoint SM partitions to Refresh and Reuse.

%% file: sections/3-motivation.tex
\section{Motivation}
\label{sec:motivation}

We characterize cached dLLM serving with LLaDA-8B-Instruct
on an NVIDIA A100 GPU, using Sangam~\cite{kedia2026sangam}
and the Azure trace described in \S6.1. Unless otherwise
specified, the experiments use a token budget of
$\tau=1024$ and an arrival rate of 1.2\,req/s. We examine how
Refresh--Reuse interference affects request progress, how GPU
resource allocation influences phase execution, and how the
atomic execution of a Refresh increases waiting time for
other requests.

\subsection{Refresh--Reuse Interference}
\label{sec:motivation:interference}

\begin{figure*}[t]
    \centering
    \begin{subfigure}[t]{0.32\textwidth}
        \centering
        \includegraphics[width=\linewidth]{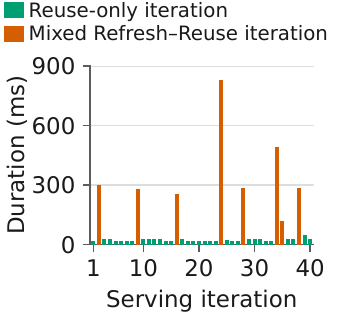}
        \caption{Serving iteration duration.}
        \label{fig:motivation-a}
    \end{subfigure}
    \hfill
    \begin{subfigure}[t]{0.32\textwidth}
        \centering
        \includegraphics[width=\linewidth]{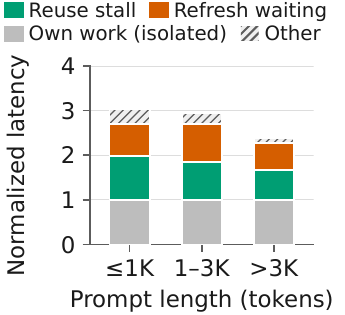}
        \caption{Request latency relative to isolation.}
        \label{fig:motivation-b}
    \end{subfigure}
    \hfill
    \begin{subfigure}[t]{0.32\textwidth}
        \centering
        \includegraphics[width=\linewidth]{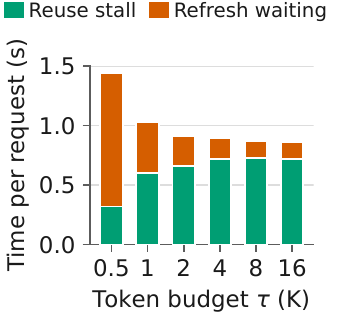}
        \caption{Sensitivity to token budget $\tau$.}
        \label{fig:motivation-c}
    \end{subfigure}
    \caption{Refresh--Reuse interference under Sangam.
    (a)~A sample of 40 consecutive serving iterations.
    (b)~Request latency normalized to isolated execution
within each prompt-length group.
    (c)~Mean per-request Reuse stall and Refresh waiting
    across token budgets.}
    \Description{Three plots characterizing iteration duration,
    request-level latency, and Refresh admission sensitivity.}
    \label{fig:motivation}
\end{figure*}

Under continuous batching, Sangam executes an admitted Refresh
together with the Reuse steps of active requests in a shared
forward pass. Requests advance to their next Reuse step only
after the serving iteration completes. Figure~\ref{fig:motivation}(a)
illustrates the resulting difference in iteration duration.
Pooling iterations across three seeds, Reuse-only
iterations have a median duration of 16.5\,ms,
compared with 237.6\,ms for mixed Refresh--Reuse
iterations, a 14$\times$ increase. Grouping mixed
iterations by Refresh context length, the slowdown increases
from approximately 6$\times$ for contexts up to 1K tokens to
33$\times$ for contexts exceeding 4K tokens. Unlike a one-time
prompt-processing operation, Refresh recurs at every output-block
boundary, repeatedly delaying the progress of co-batched
Reuse requests.

This interference also increases request-level latency.
Figure~\ref{fig:motivation}(b) breaks down end-to-end latency
relative to isolated execution across three prompt-length
groups. In addition to its isolated execution time, each
request incurs two sources of delay: \emph{Reuse stall},
the excess duration of Reuse iterations relative to a
batch-matched Reuse-only baseline, and \emph{Refresh waiting},
the time between a Refresh becoming ready and beginning
execution. Together with batching overhead, these delays
increase end-to-end latency to 2.4--3.0$\times$ the isolated
execution time. The two delay components contribute approximately
1.0--1.3\,s per request across the prompt-length groups.
Consequently, shorter requests exhibit greater relative
latency inflation, as these delays constitute a larger
fraction of their isolated execution time.

Sangam controls Refresh admission using a token budget
$\tau$. Figure~\ref{fig:motivation}(c) evaluates the
sensitivity of Reuse stall and Refresh waiting to this
budget. Smaller budgets limit the frequency of mixed
iterations, reducing Reuse stalls but increasing Refresh
queueing time. Larger budgets reduce Refresh waiting
but increase Reuse stalls. Beyond $\tau=2$K, the combined delay decreases by only
5\%, with substantial Reuse stalls remaining.
Thus, token-budget scheduling trades Refresh queueing
against Reuse progress delays, but does not eliminate
the interference introduced by executing both phases
within the same serving iteration.

\subsection{Spatial Isolation}
\label{sec:motivation:spatial}

The Reuse delays observed in
\S\ref{sec:motivation:interference} arise from coupling
Reuse execution with a full-context Refresh in the same
serving iteration. Spatial isolation relaxes this dependency
by executing the two phases concurrently on disjoint SM
partitions, allowing Reuse to make progress while a Refresh
is still running.

\begin{figure}[t]
    \centering
    \includegraphics[width=0.9\linewidth]
    {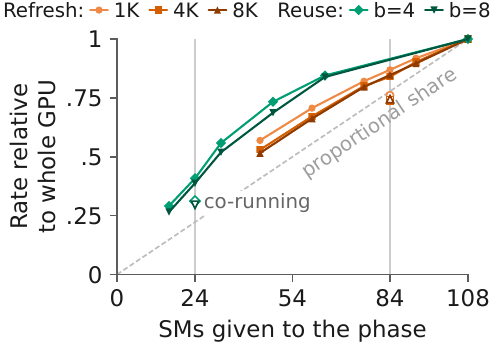}
\caption{Normalized execution rates of Refresh and Reuse
across SM allocations on an A100 with LLaDA-8B.
Solid curves show isolated execution, while hollow
markers show concurrent execution at the 24/84 SM
partition. Reuse uses an 8K-token context, with $b$
denoting batch size in this figure.
The dashed diagonal indicates proportional scaling
with SM allocation.}
    \Description{Line plot showing Refresh and Reuse
    execution rates relative to their respective
    whole-GPU rates across SM allocations.}
    \label{fig:sm-sensitivity}
\end{figure}

Figure~\ref{fig:sm-sensitivity} shows how the execution rate
of each phase varies with its SM allocation. While a Refresh
runs, Reuse on 24 SMs (22\% of the GPU) retains approximately
30\% of its whole-GPU rate at batch sizes of 4 and 8 with an
8K-token context. Although slower than whole-GPU execution,
this is far better than the 6--33$\times$ slowdown observed
when Reuse is coupled to a mixed iteration
(\S\ref{sec:motivation:interference}), indicating that a
small Reuse partition is sufficient to keep Reuse progressing.

Isolation has a cost for Refresh. On the remaining 84 SMs, a
Refresh running alone is 15--19\% slower than on the whole
GPU, and under co-execution it retains 74--76\% of its
whole-GPU rate, because the two phases still share GPU memory
resources. Moreover, static partitioning cannot reclaim SMs
from an idle Reuse phase while a Refresh is running, and
atomic Refresh execution still leaves shorter Refreshes
blocked behind longer ones. Spatial isolation therefore
removes the direct execution dependency between the phases,
but it does not by itself solve idle-resource reclamation or
head-of-line blocking among Refreshes.

\subsection{Atomic Refresh Blocking}
\label{sec:motivation:atomic}

Spatial isolation does not eliminate head-of-line
blocking among Refreshes. In the Sangam runs of
\S\ref{sec:motivation:interference}, 35\% of Refreshes
become ready during another Refresh's execution,
with a median remaining execution time of 167\,ms.
Reducing this blocking requires finer-grained
Refresh execution.

\begin{figure}[t]
    \centering
    \includegraphics[width=\linewidth]{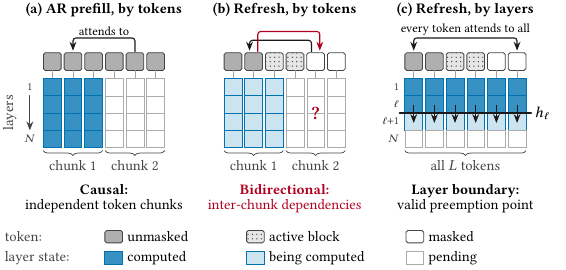}
    \caption{Execution dependencies in (a) causal AR prefill
    and (b) bidirectional Refresh. Layer boundaries provide
    valid suspension points because the hidden states
    $h_\ell$ of all positions are available (c).}
    \Description{Three panels showing a row of tokens with
    a stack of layers under each token: AR prefill split
    into two token chunks, a dLLM Refresh split the same
    way with attention in both directions, and a dLLM
    Refresh split at a layer boundary.}
    \label{fig:layers}
\end{figure}

In AR serving, causal attention allows prefill to
be divided into independently executable token
chunks~\cite{agrawal2024taming}
(Figure~\ref{fig:layers}(a)).
However, bidirectional attention creates dependencies
between token chunks, including masked positions,
preventing the direct application of chunked prefill
to full-context Refresh operations
(Figure~\ref{fig:layers}(b)).
Transformer-layer boundaries instead provide natural
preemption points, where the hidden states of all
positions are available for subsequent computation
(Figure~\ref{fig:layers}(c)).

%% file: sections/4-systemDesign.tex
\providecommand{\sys}{dLLMSlice}
\section{\sys{} Design}
\label{sec:design}

\subsection{Overview}
\label{sec:design:overview}

\begin{figure*}[t]
    \centering
    \includegraphics[width=\textwidth]
    {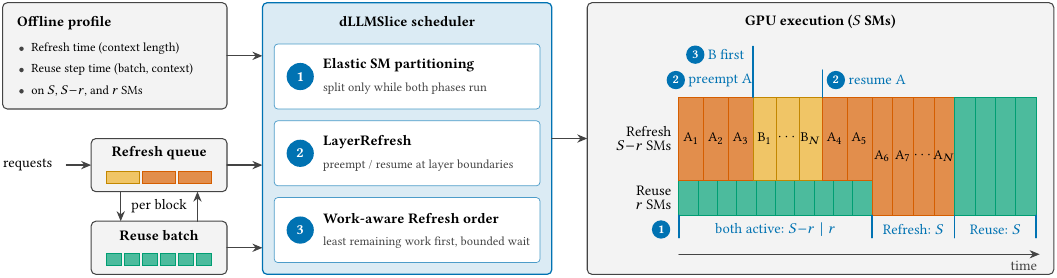}
    \caption{\sys{} overview. The scheduler coordinates a
    Refresh queue and a Reuse batch using execution-time
    estimates from an offline GPU profile.
    \cnum{1}~SM allocation follows the active phases
    (\S\ref{sec:design:elastic});
    \cnum{2}~Refresh~A is preempted at a layer boundary
    and later resumed
    (\S\ref{sec:design:layerrefresh}); and
    \cnum{3}~Refresh~B executes before A resumes
    based on work-aware scheduling
    (\S\ref{sec:design:scheduling}).}
    \Description{Block diagram with an offline profile,
    a Refresh queue, and a Reuse batch feeding the
    dLLMSlice scheduler. A GPU execution timeline
    illustrates SM allocation, layer-level preemption,
    and Refresh ordering.}
    \label{fig:overview}
\end{figure*}

Figure~\ref{fig:overview} illustrates the architecture
of \sys{}. Refresh and Reuse are scheduled independently
and can execute concurrently on disjoint SM partitions.
A request enters the Refresh queue upon arrival and at
each subsequent output-block boundary. After completing
its Refresh, the request joins the Reuse batch for the
remaining denoising steps of that block. Suspended
Refreshes retain their execution state and return to
the Refresh queue until selected for resumption.

The concurrent SM partition is selected through offline
serving-level calibration. An offline GPU profile provides
execution-time estimates that guide Refresh ordering and
preemption decisions. The scheduler selects the next
Refresh by estimated remaining work and coordinates SM
allocation through LayerRefresh, which enables a running
Refresh to be suspended, resumed, or assigned different
SM resources at Transformer-layer boundaries.

\subsection{Elastic SM Partitioning}
\label{sec:design:elastic}

\sys{} separates Refresh and Reuse execution onto
disjoint sets of SMs, allowing independent progress.
Let $S$ denote the total number of GPU SMs and $r$
the number allocated to Reuse. When both phases are
active, Reuse executes on $r$ SMs and Refresh on
the remaining $S-r$ SMs. Unlike systems that dynamically
adjust the concurrent SM allocation~\cite{lin2026bullet,
gao2026duetserve,hong2025semipd,chen2026muxwise},
\sys{} maintains a fixed partition ratio during concurrent
execution. Elasticity refers to the ability of the active
phase to reclaim the SMs of an idle phase.

\sys{} creates two disjoint SM partitions using CUDA
Green Contexts at worker initialization. Partitioned
execution uses the corresponding Green Context streams,
while whole-GPU execution uses an ordinary CUDA stream.
Model weights and KV-cache storage remain shared.
The phases still interfere through shared memory
bandwidth and caches (\S\ref{sec:motivation:spatial}).

Reuse selects its SM allocation at each serving
iteration, whereas Refresh can change its allocation
at Transformer-layer boundaries. When the Reuse batch
becomes empty, the next Refresh layer can execute on the
full GPU. Similarly, Reuse uses the full GPU when no
Refresh is running. CUDA streams and event dependencies
coordinate these transitions without concurrent execution
on overlapping SM sets, interrupting executing kernels,
or recomputing completed layers.

Phase-level execution profiles alone do not capture
the effects of queueing and scheduling on end-to-end
latency. We therefore select the concurrent SM partition
through offline serving-level calibration, maximizing
SLO-compliant goodput on a held-out workload trace.
The selected partition remains fixed during serving
and can be recalibrated for substantially different
workload characteristics.

\subsection{LayerRefresh: Layer-Granular Refresh Execution}
\label{sec:design:layerrefresh}

Building on the execution dependencies identified
in \S\ref{sec:motivation:atomic}, LayerRefresh executes
a Refresh one Transformer layer at a time.
After layer $\ell$ completes, the hidden states
$h_\ell$ of all $L$ positions form the complete input
to layer $\ell+1$, enabling suspension and SM
reallocation without recomputing completed layers.
Algorithm~\ref{alg:refresh} summarizes the execution loop.

When the scheduler requests preemption
(\S\ref{sec:design:scheduling}), the running Refresh
completes its current layer before releasing its SM
allocation. The runtime retains the hidden states,
next-layer index, and allocated KV-cache pages.
The saved hidden states occupy $2Ld$ bytes in GPU
memory using bfloat16 (BF16), where $L$ is the sequence
length and $d$ is the hidden dimension (32\,MiB for
LLaDA-8B at 4K tokens). Upon resumption, execution
continues from the next layer, and the KV cache becomes
available to Reuse only after Refresh completion.
At most three Refreshes may be suspended simultaneously
to limit memory retention, corresponding to 96\,MiB
of saved hidden states for three LLaDA-8B Refreshes
at a 4K-token context, excluding retained KV-cache pages.
LayerRefresh reduces the execution granularity for
preemption from a full Refresh to a single Transformer
layer. Finer-grained suspension at operator boundaries
would require managing additional intermediate
execution state.

LayerRefresh preserves the original forward-pass
computation without introducing additional approximations.
Rather than assuming numerical invariance under SM
reallocation, we verify exactness empirically.
All tested Refreshes, including suspended and resized
ones, produced bitwise-identical logits and matching
per-layer KV-cache checksums relative to uninterrupted
execution (\S\ref{sec:eval:overhead}).

\begin{algorithm}[t]
\caption{Refresh execution and layer-level preemption}
\label{alg:refresh}
\small
\begin{algorithmic}[1]
\Procedure{RunRefresh}{$R, \mathcal{Q}$}
  \While{$R.\ell < N$}
    \If{\Call{ReuseBatchEmpty}{}}
      \State $A \gets S$
    \Else
      \State $A \gets S-r$
    \EndIf

    \State $R.h \gets \Call{ExecuteLayer}{R, R.\ell, A}$
    \State $R.\ell \gets R.\ell + 1$

    \If{$R.\ell < N$ \textbf{and} \Call{EventPending}{}}
      \State $H \gets \Call{SelectEligible}{\mathcal{Q}}$
      \If{$H \neq \varnothing$ \textbf{and}
          \Call{ShouldPreempt}{R,H}}
        \State \Call{Suspend}{R}
        \State $\mathcal{Q} \gets
          (\mathcal{Q} \setminus \{H\}) \cup \{R\}$
        \State \Return $H$
      \EndIf
    \EndIf
  \EndWhile

  \State \Call{CompleteRefresh}{R}
  \State \Return $\varnothing$
\EndProcedure
\end{algorithmic}
\end{algorithm}

\subsection{Refresh Scheduling}
\label{sec:design:scheduling}

\sys{} executes one Refresh at a time, prioritizing
requests by their estimated remaining computational work.
Since the actual output length is unknown at arrival,
the estimate uses the prompt length and maximum
generation budget. For request $i$, let $L_i$ denote
the full context length and $n_i=\lceil(L_i-s_i)/b\rceil$
the number of remaining output blocks, where $s_i$
is the start position of the current block in the
full sequence and $b$ is the block size.
The estimated remaining work is

\begin{equation}
\widehat{W}_i =
n_i \left(
N\widehat{T}_{R}(L_i)
+ K\widehat{T}_{U}(1,L_i)
\right),
\label{eq:remaining-work}
\end{equation}

where $N$ is the number of Transformer layers, $K$
is the number of Reuse steps per block (15 in our
configuration), and $\widehat{T}_{R}$ and
$\widehat{T}_{U}$ are the profiled per-layer Refresh
and per-step Reuse execution times, respectively.
These estimates are obtained from isolated whole-GPU
measurements, with Reuse evaluated at batch size one.
By default, waiting and suspended Refreshes are ordered
by increasing $\widehat{W}_i$, with ties resolved by
request arrival time.

Let $R$ denote the running Refresh and $H$ the
highest-priority eligible waiting Refresh.
Preemption is permitted when $H$ has higher scheduling
priority and its estimated remaining Refresh execution
time is shorter than that of $R$.
Further preemption of $R$ is disabled once its
accumulated suspension time reaches its estimated
uninterrupted execution time.
The scheduler also permits a one-time execution-order
exchange between a running Refresh and a shorter
waiting Refresh when only one Refresh is waiting,
allowing the shorter request to enter Reuse earlier.
This exception applies regardless of request-level
priority when neither Refresh has previously been
suspended or participated in such an exchange.

To mitigate starvation, \sys{} uses wait-based priority
promotion. The scheduler accumulates each request's
queueing time across earlier Refreshes and the elapsed
time since its current Refresh became ready, including
execution and suspension time.
Requests exceeding a threshold $X$ receive priority
over other requests and are ordered by arrival time.
This policy does not guarantee a strict waiting-time
bound. We set $X$ to four times the mean isolated
request latency by default to balance goodput and
tail latency. We characterize its sensitivity in
\S\ref{sec:eval:ablation}.

\textsc{EventPending} indicates that a scheduling
reevaluation is required following a change in the
waiting pool or execution state, or when a Refresh
starts or resumes. Scheduling decisions are thus
event-driven rather than periodic, with preemption
taking effect at layer boundaries.
Refresh eligibility also depends on KV-cache
availability.

%% file: sections/5-implementation.tex
\section{Implementation}
\label{sec:implementation}

\sys{} extends Sangam's colocated serving runtime
with approximately 3.3K lines of Python and a
1.1K-line offline profiler, along with modifications
to Sangam's worker and model code. The system uses
PyTorch and FlashInfer~\cite{ye2025flashinfer} for
model execution and paged KV-cache attention, and
supports LLaDA-8B and Dream-7B.

SM partitioning uses the \texttt{cuda-python} driver
bindings, with a nonblocking CUDA stream associated
with each Green Context. Partition management occurs
within the serving process, without requiring a CUDA
Multi-Process Service (MPS) daemon or modifications
to the cluster-level scheduler.

LayerRefresh extends the forward methods of LLaDA
and Dream to dispatch individual Transformer layers
separately, with token embedding in the first slice
and normalization and output projection in the final
slice. Paged-attention execution state is maintained
in thread-local storage to isolate concurrent
Refresh and Reuse execution.

The main worker thread handles scheduling and
continuously batched Reuse operations, while a
dedicated thread executes Refresh layers. The threads
coordinate through a condition variable and CUDA
events to synchronize execution and SM allocation
transitions.

We retain Sangam's CUDA Graph execution for whole-GPU
Reuse, while partitioned Reuse and Refresh layers
execute eagerly to avoid the memory overhead of
capturing partition-specific CUDA Graphs.
We quantify these performance costs in
\S\ref{sec:eval:ablation} and runtime and profiling
overheads in \S\ref{sec:eval:overhead}.

%% file: sections/6-evaluation.tex
\section{Evaluation}
\label{sec:eval}

We evaluate \sys{} across two dLLMs, three workloads,
and two GPUs, examining serving capacity, latency,
sensitivity to workload conditions, design contributions,
and execution overhead.

\subsection{Experimental Setup}
\label{sec:eval:setup}

\begin{table}[t]
\centering
\small
\caption{Workload characteristics. Prompt lengths use the
LLaDA-8B tokenizer. SLOs correspond to LLaDA-8B / Dream-7B.}
\label{tab:workloads}
\begin{tabular}{lrrrr}
\toprule
Workload & Prompt & Budget & Rate & SLO \\
         & (median / max) & (tokens) & (req/s) & (s) \\
\midrule
Azure        & 2{,}059 / 7{,}686 & 832 & 1.2  & 1.55 / 1.50 \\
LongBench QA & 8{,}542 / 8{,}543 & 160 & 0.8  & 2.07 / 1.91 \\
arXiv        & 4{,}870 / 8{,}285 & 416 & 0.16 & 9.76 / 9.45 \\
\bottomrule
\end{tabular}
\end{table}

\paragraph{\textbf{Environment.}}
All experiments run on a single NVIDIA A100-80GB PCIe
GPU with 108 SMs, except for the cross-GPU evaluation
on an NVIDIA L40S (\S\ref{sec:eval:generality}).
We use PyTorch~2.8, CUDA~12.8, and FlashInfer~0.6.3.

\paragraph{\textbf{Models.}}
We evaluate LLaDA-8B-Instruct~\cite{nie2025largelanguagediffusionmodels}
and Dream-7B~\cite{ye2025dream}, with 32 and 28
Transformer layers, respectively, using BF16 weights
and KV caches. Both models use block-wise decoding with
DualCache-style caching~\cite{wu2026fast}, a block size
of $b=32$, and two tokens unmasked per step.
For LLaDA-8B, we extend the native 4K context using
NTK-based RoPE scaling with a factor of
4~\cite{liu2026longllada}. 

\paragraph{\textbf{Workloads.}}
Table~\ref{tab:workloads} summarizes the three workloads.
Azure~\cite{stojkovic2025dynamollm} derives its request
lengths from a production trace of code requests and
contains mixed prompt and response lengths.
LongBench QA~\cite{bai2024longbench} and arXiv
summarization~\cite{cohan2018arxiv} represent
long-document question answering and scientific article
summarization, two tasks relevant to LLM-assisted
scientific research. They feature long prompts with
relatively short and long responses, respectively.
LongBench QA prompts are truncated to fit the context
limit. Each run serves 300 requests with Poisson arrivals.
The output budget is fixed per workload, and each
request generates its reference output length rounded
up to whole blocks. All systems generate the same number of tokens for
each request, but the actual output length is not
provided to the scheduler. Because the generation budget is fixed within each
workload, our remaining-work estimate differentiates
requests by their context length and block progress.

\paragraph{\textbf{Compared systems.}}
We compare four systems.
\emph{Fast-dLLM}~\cite{wu2026fast} serves one request
at a time in arrival order using the same decoding
configuration, without interference between requests.
\emph{Sangam}~\cite{kedia2026sangam} uses colocated
execution with deficit token-budget scheduling.
We tune its token budget separately for each workload
and model to optimize goodput. The selected budgets
for Azure, LongBench QA, and arXiv are 1{,}024, 512,
and 1{,}024 tokens for LLaDA-8B, and 4{,}096, 256,
and 1{,}024 tokens for Dream-7B, respectively.
\emph{Sangam-WA} extends Sangam with the work-aware
Refresh order and priority promotion of \sys{}
(\S\ref{sec:design:scheduling}), retaining the same
token budgets. This comparison isolates the benefits
of our execution mechanisms from those of work-aware
scheduling.
\emph{\sys{}} uses a fixed concurrent SM partition for
each model--GPU combination, calibrated on a held-out
Azure workload (\S\ref{sec:design:elastic}).
On the A100, we allocate 24 Reuse SMs for LLaDA-8B
and 32 for Dream-7B, using the same allocation across
all three workloads. We permit at most three suspended
Refreshes. Both Sangam-WA and \sys{} use a priority
promotion threshold $X$ of four times the mean isolated
request latency, unless otherwise specified.

We restrict the
comparison to systems using the same attention and
caching configuration. dLLM-Serve~\cite{fan2026dllm}
additionally employs head-centric sparse attention,
which changes the underlying inference computation.

\paragraph{\textbf{Metrics.}}
Following prior work~\cite{chang2026dilaserve},
we define the latency SLO as a multiple of the
workload's mean isolated request latency, measured
by serving each request alone on the GPU.
We use $2\times$ by default.
We report \emph{serving capacity}, the highest arrival
rate at which at least 80\% of requests meet the SLO,
estimated by linear interpolation at the first crossing
of this target. We also report \emph{goodput}, the
number of requests meeting the SLO per second, and
median and 99th-percentile end-to-end latency.

\paragraph{\textbf{Methodology.}}
For fixed-load experiments, we use request rates
corresponding to approximately 70\% of the saturation
throughput measured with Sangam (at a budget of
1{,}024 tokens) on LLaDA-8B, and retain the same
rates for Dream-7B (Table~\ref{tab:workloads});
we call them the main rates.
On the A100, we use three seeds at the main rates
and around the capacity crossings of all systems.
Seeds vary the arrival times and request order.
We report three-seed means for serving capacity,
goodput, and latency.

\subsection{End-to-End Serving Performance}
\label{sec:eval:performance}

\paragraph{\textbf{Serving capacity.}}
\input{tables/tab_capacity}

Table~\ref{tab:serving-capacity} reports serving capacity
at the 80\% attainment target. \sys{} achieves the highest
mean capacity among the colocated systems across all six
model--workload combinations. Compared with Sangam,
\sys{} increases serving capacity by 9--30\% for
LLaDA-8B and 7--21\% for Dream-7B.
The gain over Sangam holds in every seed and the
lowest capacity of \sys{} exceeds the highest capacity of Sangam for
both models.
The largest gains occur on Azure, where \sys{} sustains
30\% and 21\% higher request rates than Sangam-WA for
LLaDA-8B and Dream-7B, respectively.

On arXiv, \sys{} increases capacity by 6--14\%
relative to Sangam-WA. On LongBench QA, however, the two systems achieve
comparable capacity. Its long prompts and short responses
make execution more Refresh-dominated, leaving less
opportunity to benefit from Reuse isolation.
Work-aware Refresh scheduling accounts for most of
the capacity improvement, with smaller additional
gains from SM partitioning and LayerRefresh.

Compared with the stronger of Fast-dLLM and Sangam
for each configuration, \sys{} increases serving
capacity by 30\% and 21\% on Azure, 8\% and 7\%
on LongBench QA, and 5\% and 1\% on arXiv, for
LLaDA-8B and Dream-7B, respectively.

\paragraph{\textbf{Goodput and latency.}}
\input{tables/tab_mainPerformance}

Table~\ref{tab:main} reports goodput and end-to-end latency
at the main request rates. These rates exceed the serving
capacities reported in Table~\ref{tab:serving-capacity},
allowing us to examine system behavior under high load.

\sys{} achieves the highest goodput across both models
and all three workloads, improving over Sangam by
20--45\% for LLaDA-8B and 15--28\% for Dream-7B.
Compared with Sangam-WA, which employs the same work-aware
scheduling policy, \sys{} improves goodput by 13--32\%
and 8--18\%, respectively. This remaining gain comes from
SM partitioning and LayerRefresh, which Sangam-WA lacks.
These goodput gains hold across all three seeds, with
per-seed improvements of 12--49\% over Sangam and
7--32\% over Sangam-WA. The coefficient of variation
(CV) of \sys{} goodput is at most 4.8\%.

Relative to Sangam, \sys{} reduces median latency by
12--31\% across all six configurations.
On LongBench QA, p99 latency also decreases by 16--22\%,
consistent with the reduction in Refresh waiting time
observed in \S\ref{sec:eval:ablation}.
On Azure, p99 remains within 3\% of Sangam's.
On arXiv, however, p99 increases by 11--19\%.
Its long responses require repeated Refresh operations,
making requests more susceptible to accumulated Refresh
delays. For the three slowest requests per seed under
\sys{}, Refresh waiting time approximately doubles
relative to Sangam, while Refresh execution takes
approximately 20\% longer. These delays outweigh the
savings from reduced Reuse stalls. Reducing the priority
promotion threshold from $4\times$ to $2\times$ mitigates
this cost, bringing the p99 excess on arXiv to at most
7\%, at a goodput cost of 2--7\%
(\S\ref{sec:eval:ablation}).
Although p99 latency exhibits higher variability across
the colocated systems (5.5--22.2\% CV), the reductions
on LongBench QA and the increases on arXiv relative
to Sangam persist across all three seeds.

\begin{figure}[t]
    \centering
    \includegraphics[width=\columnwidth]
    {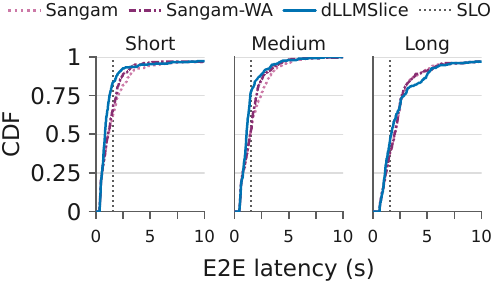}
    \caption{End-to-end latency distribution by request
    length on Azure for LLaDA-8B at 1.2\,req/s.
    Results pool three seeds. The dotted line marks the SLO.}
    \Description{Three cumulative latency distributions
    for short, medium, and long requests, comparing
    Sangam, Sangam-WA, and dLLMSlice.}
    \label{fig:e2e-cdf}
\end{figure}

\paragraph{\textbf{Performance by request length.}}
Figure~\ref{fig:e2e-cdf} shows the end-to-end latency
distribution on Azure for LLaDA-8B, with requests grouped
by total prompt and output length.
Relative to Sangam-WA, \sys{} increases SLO attainment
from 65.3\% to 83.7\% for short requests and from 53.3\%
to 77.7\% for medium requests.
Median latency decreases by 25\%, 22\%, and 16\%
for short, medium, and long requests, respectively.
Shorter requests benefit most from independent Reuse
execution and layer-granular Refresh scheduling.
For longer requests, the latency distributions cross,
reflecting the trade-off between reduced Reuse stalls
and additional Refresh delays.
\subsection{Load and SLO Sensitivity}
\label{sec:eval:sensitivity}

\begin{figure}[t]
    \centering
    \includegraphics[width=\columnwidth]{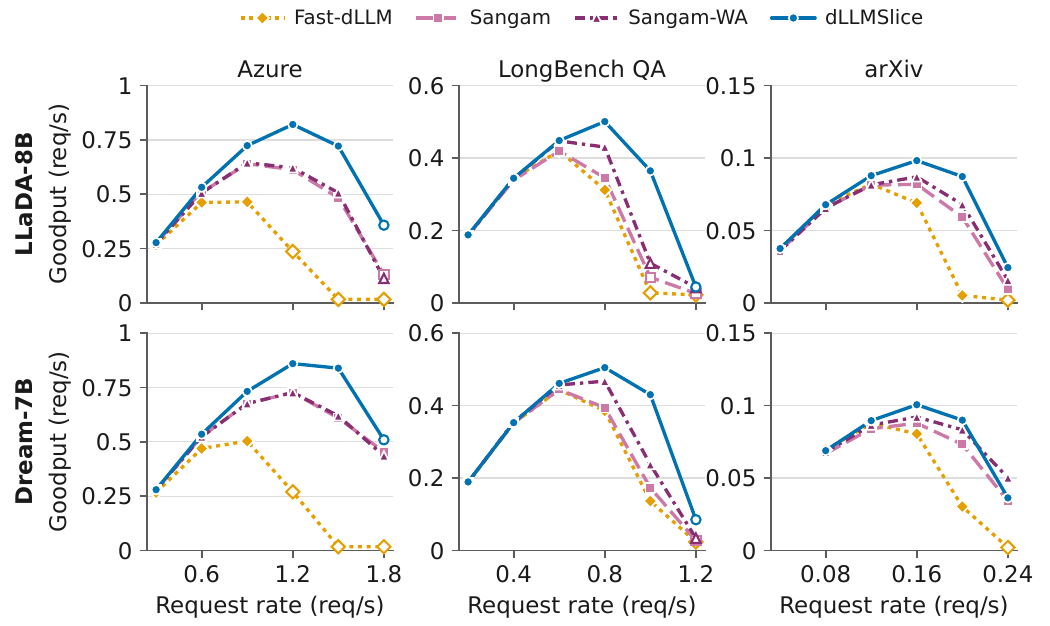}
    \caption{Goodput across offered request rates at the
    $2\times$ SLO. Hollow markers indicate overload
    (achieved throughput below 97\% of the offered rate).}
    \label{fig:goodput-rate}
\end{figure}

\paragraph{\textbf{Request rate.}}
Figure~\ref{fig:goodput-rate} shows goodput across
request rates. Under light load, \sys{} achieves
comparable goodput to the colocated baselines, as
interference between Refresh and Reuse is limited.
The benefits become more pronounced as load increases.
On Azure, at 0.9\,req/s, which is within the mean serving
capacity of \sys{}, its goodput is 13\% and 8\% higher
than Sangam's for LLaDA-8B and Dream-7B, respectively.
At 1.2\,req/s, these gains increase to 34\% and 18\%.
On LongBench QA and arXiv, the systems achieve
comparable goodput below serving capacity, with larger
differences under higher load.

\sys{} also delays the decline in goodput as demand
increases. On LongBench QA, Sangam's goodput declines
beyond 0.6\,req/s, whereas that of \sys{} continues
to increase until 0.8\,req/s.
Across the measured rates, \sys{} achieves higher
peak goodput than Sangam for both models and all
three workloads. 

\begin{figure}[t]
    \centering
    \includegraphics[width=\columnwidth]{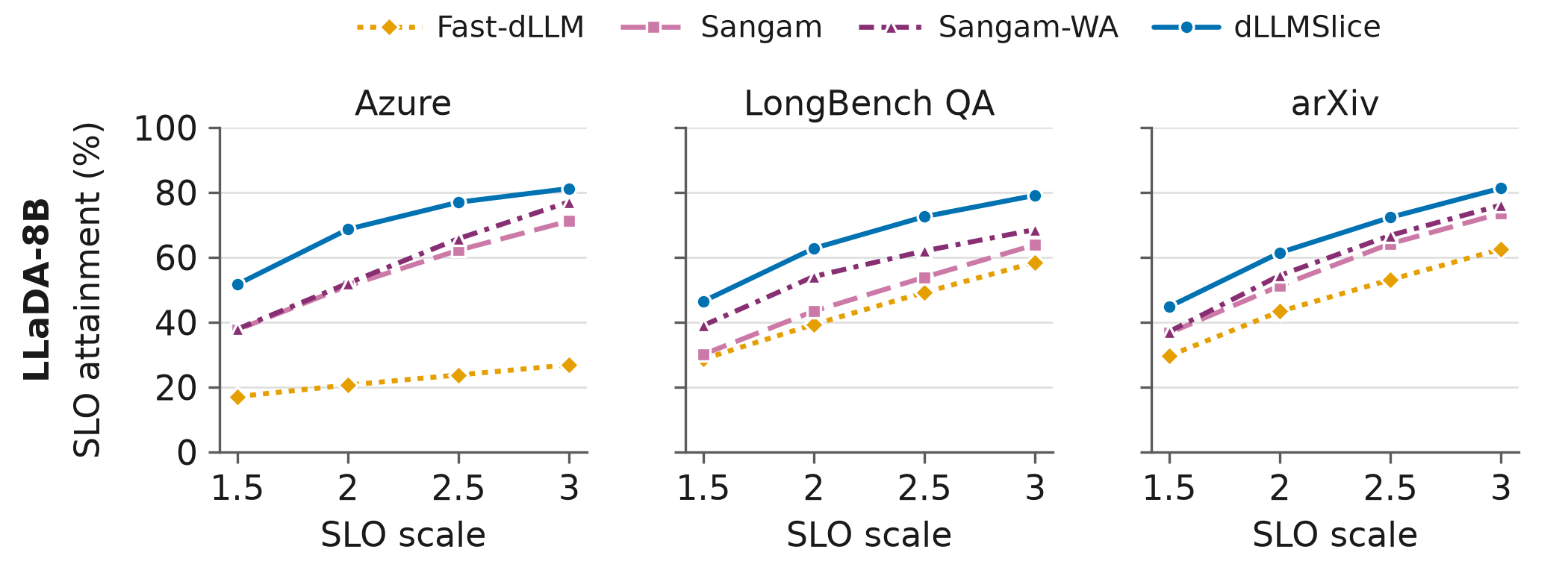}
\caption{SLO attainment across SLO scales for
LLaDA-8B at the main request rates.}
    \label{fig:slo}
\end{figure}

\paragraph{\textbf{SLO sensitivity.}}
Figure~\ref{fig:slo} shows SLO attainment for
LLaDA-8B at the main request rates as the SLO
scale varies from 1.5$\times$ to 3$\times$.
\sys{} achieves the highest attainment across all
evaluated SLOs, with larger gains under tighter
deadlines. Relative to Sangam-WA, \sys{} satisfies
the SLO for 36\%, 19\%, and 21\% more requests on
Azure, LongBench QA, and arXiv at 1.5$\times$,
respectively. At 3$\times$, these gains decrease
to 5\%, 16\%, and 7\%.
At this SLO, \sys{} reaches the 80\% attainment
target on Azure and arXiv, while none of the
baselines does. The smaller gains under looser
SLOs reflect their greater tolerance for delays
caused by inter-request interference.
Dream-7B exhibits a similar trend.

To examine sensitivity to the SLO definition,
we also assign each request a deadline of twice
its own isolated latency. Under this definition,
\sys{} satisfies the SLO for 24--26\% more requests
than Sangam-WA across the three workloads for
LLaDA-8B.

\subsection{Ablation and Performance Breakdown}
\label{sec:eval:ablation}

\begin{figure}[t]
    \centering
    \includegraphics[width=\columnwidth]{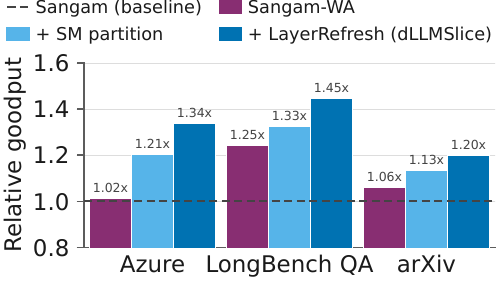}
    \caption{Incremental goodput contributions of \sys{}
    mechanisms for LLaDA-8B at the main request rates,
    normalized to Sangam and averaged over three seeds.}
    \label{fig:ablation}
\end{figure}

\paragraph{\textbf{Design contributions.}}
Figure~\ref{fig:ablation} shows the incremental
contribution of each mechanism for LLaDA-8B at the
main request rates.
Work-aware Refresh scheduling increases goodput by
2\%, 25\%, and 6\% on Azure, LongBench QA, and arXiv,
respectively.
Introducing static SM partitioning while retaining
atomic Refresh execution provides additional gains
of 19\%, 6\%, and 7\%.
LayerRefresh further improves goodput by 11\%, 9\%,
and 6\%, respectively, through the combined effects
of Refresh suspension and elastic resource reclamation
at layer boundaries.

SM partitioning substantially reduces long Reuse delays.
The p99 Reuse-step latency decreases from 489--680\,ms
under Sangam-WA to 50--72\,ms with static partitioning,
although median step latency increases from 17--18\,ms
to 31--40\,ms.
Partitioned Reuse also executes without CUDA Graphs
(\S\ref{sec:implementation}).
However, separate whole-GPU measurements show that
eager execution increases Reuse-step latency by at
most 6\% at batch sizes of 1, 4, and 8.

\begin{figure}[t]
    \centering
    \includegraphics[width=\columnwidth]{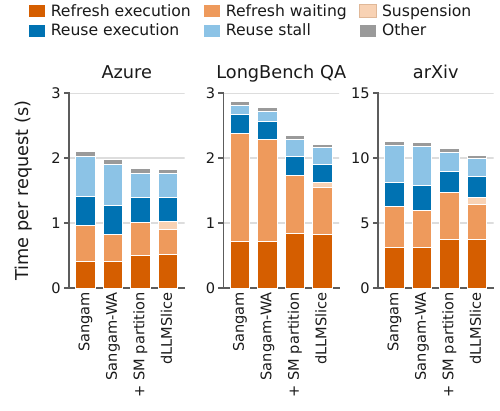}
    \caption{Mean end-to-end latency breakdown for
    LLaDA-8B across ablation configurations at the
    main request rates.}
    \label{fig:time-accounting}
\end{figure}

\paragraph{\textbf{Latency breakdown.}}
Figure~\ref{fig:time-accounting} decomposes mean
end-to-end latency across the ablation configurations.
The dominant source of improvement differs across
workloads.
On Azure and arXiv, SM partitioning reduces Reuse
stall time by 41\% and 51\%, respectively.
On LongBench QA, where Reuse stalls are relatively
small, the primary benefit is a 42\% reduction in
Refresh waiting time.
These improvements come at the cost of a 17--22\%
increase in Refresh execution time under partitioning.

LayerRefresh further reduces Refresh waiting time
by 19--24\% across the three workloads, while
introducing an average suspension time of
0.07--0.53\,s per request.
The reduction in waiting offsets the suspension
cost, resulting in lower mean end-to-end latency.
These results show how spatial isolation and
layer-granular execution address complementary
sources of latency.

\paragraph{\textbf{Waiting-time threshold.}}
The waiting-time threshold $X$ controls the trade-off
between goodput and tail latency.
We evaluate its sensitivity on Azure and arXiv,
using $X=4\times$ the mean isolated latency as the
default.
Increasing $X$ to $8\times$ improves goodput by
only 2.8\% on arXiv while increasing p99 latency
by 23\% in a single-seed experiment.
Conversely, reducing $X$ to $2\times$ decreases
arXiv p99 latency by approximately 13\% for
LLaDA-8B and 11\% for Dream-7B across three seeds.
A smaller threshold therefore mitigates tail
latency at a goodput cost of 2--7\%.

\paragraph{\textbf{SM partition selection.}}
We calibrate the SM split once per model using
a held-out Azure workload.
Goodput peaks at 24 Reuse SMs for LLaDA-8B and
32 for Dream-7B, falling to 51\% and 63\% of
their respective peak values when 80 SMs are
assigned to Reuse.
Performance is relatively insensitive to small
changes around the selected split.
For LLaDA-8B, the goodput difference between
24 and 32 Reuse SMs is less than 2\% during
calibration.
In a separate single-seed experiment on Azure at
1.2\,req/s, online partition selection achieves
0.839\,req/s, compared with 0.851\,req/s for the
calibrated fixed partition ($r=24$).
\sys{} therefore retains the calibrated split
during concurrent execution and reclaims idle
SMs when only one phase is active.
\subsection{Cross-GPU Evaluation}
\label{sec:eval:generality}
\input{tables/tab_l40s}

To evaluate the portability of \sys{}, we repeat the
colocated serving experiments with LLaDA-8B on an
NVIDIA L40S, recalibrating the SM allocation on a
held-out Azure workload to 32 Reuse SMs and 110
Refresh SMs while retaining the same execution and
scheduling mechanisms.
The SLOs for Azure, LongBench QA, and arXiv are
2.03, 2.45, and 12.13\,s, respectively, with
Sangam and Sangam-WA token budgets of 2,048,
1,024, and 2,048.

Table~\ref{tab:l40s} shows that \sys{} increases
serving capacity over Sangam by 16\%, 30\%, and 5\%
on Azure, LongBench QA, and arXiv, respectively,
while improving goodput by 15\%, 39\%, and 10\%
at the high-load rates. Relative to Sangam-WA,
capacity improves by 9--29\% and goodput by
12--27\%.

The largest difference across GPUs occurs on
LongBench QA, where the capacity gain over Sangam
increases from 9\% on the A100 to 30\% on the L40S.
Despite having more SMs (142 versus 108), the L40S
provides less memory bandwidth (864 versus
1,935\,GB/s). Whole-GPU Refresh execution times
are comparable, but Reuse steps take 28--101\%
longer on the L40S at batch sizes of 1, 4, and 8.
Near serving capacity, 32--39\% of Reuse time in
Sangam is spent behind Refresh execution on the
L40S, compared with 17--25\% on the A100, leaving
greater opportunity for spatial isolation.
For heterogeneous HPC systems, these results
suggest that GPU resource allocation for inference
should account for phase-specific performance and
interference rather than SM count alone.
\subsection{Overhead and Exactness}
\label{sec:eval:overhead}

In isolated whole-GPU measurements, executing a Refresh
one layer at a time takes within 0.2\% of the execution
time of an uninterrupted forward pass.
Changing the Refresh allocation from 84 to 108 SMs
at a layer boundary introduces a median host-side
delay of 0.065\,ms, while resuming a suspended Refresh
takes 1.33\,ms at the median.
A scheduling decision takes 84.7\,$\mu$s at the median
and 156.3\,$\mu$s at the 99th percentile.
Offline profiling takes approximately 35 minutes
per model.

We verify the numerical equivalence of LayerRefresh
against uninterrupted Refresh execution.
Under load, we compare 426 Refreshes for each model
on A100 and an additional 426 Refreshes for
LLaDA-8B on L40S.
These include Refreshes that are suspended, resumed,
or change their SM allocation.
In all tested cases, the Refresh logits are bitwise
identical and the per-layer KV-cache checksums match.

%% file: tables/tab_capacity.tex
\begin{table}[t]
\centering
\small
\setlength{\tabcolsep}{2pt}
\caption{Serving capacity (req/s) at 80\% attainment of the
$2\times$ latency SLO, averaged over three seeds. Bold indicates
the highest capacity in each row.}
\label{tab:serving-capacity}
\begin{tabular}{@{}llrrrr@{}}
\toprule
Model & Workload & Fast-dLLM & Sangam & Sangam-WA & \sys{} \\
\midrule
LLaDA-8B
 & Azure        & 0.532  & 0.703  & 0.701  & \textbf{0.912} \\
 & LongBench QA & 0.468  & 0.461  & 0.503  & \textbf{0.504} \\
 & arXiv        & 0.0910 & 0.0849 & 0.0842 & \textbf{0.0960} \\
\midrule
Dream-7B
 & Azure        & 0.552  & 0.782  & 0.780  & \textbf{0.946} \\
 & LongBench QA & 0.510  & 0.512  & 0.536  & \textbf{0.550} \\
 & arXiv        & 0.0998 & 0.0893 & 0.0948 & \textbf{0.1009} \\
\bottomrule
\end{tabular}
\end{table}

%% file: tables/tab_mainPerformance.tex
\begin{table*}[t]
\centering
\small
\setlength{\tabcolsep}{4pt}
\caption{Goodput (req/s) at the $2\times$ latency SLO
and end-to-end latency (s) at the main request rates,
averaged over three seeds. Bold indicates the highest
goodput and lowest latency per model and workload.}
\label{tab:main}
\begin{tabular}{@{}llrrrrrrrrr@{}}
\toprule
 & & \multicolumn{3}{c}{Azure (1.2 req/s)} & \multicolumn{3}{c}{LongBench QA (0.8 req/s)} & \multicolumn{3}{c}{arXiv (0.16 req/s)} \\
\cmidrule(lr){3-5} \cmidrule(lr){6-8} \cmidrule(lr){9-11}
Model & System & Goodput & P50 & P99 & Goodput & P50 & P99 & Goodput & P50 & P99 \\
\midrule
LLaDA-8B & Fast-dLLM & 0.237 & 7.76 & 20.6 & 0.312 & 2.64 & 9.1 & 0.0690 & 11.29 & 41.7 \\
 & Sangam & 0.613 & 1.51 & \textbf{12.3} & 0.345 & 2.37 & 8.8 & 0.0819 & 9.58 & \textbf{33.6} \\
 & Sangam-WA & 0.622 & 1.47 & 12.7 & 0.430 & 1.88 & 9.0 & 0.0870 & 9.18 & 36.7 \\
 & dLLMSlice & \textbf{0.821} & \textbf{1.14} & 12.7 & \textbf{0.500} & \textbf{1.64} & \textbf{6.9} & \textbf{0.0982} & \textbf{8.03} & 37.3 \\
\midrule
Dream-7B & Fast-dLLM & 0.270 & 6.44 & 18.5 & 0.385 & 1.98 & 7.2 & 0.0805 & 9.36 & 36.6 \\
 & Sangam & 0.726 & 1.23 & 11.5 & 0.394 & 1.95 & 7.3 & 0.0878 & 8.77 & \textbf{30.7} \\
 & Sangam-WA & 0.726 & 1.22 & \textbf{11.4} & 0.467 & 1.55 & 7.6 & 0.0920 & 8.44 & 32.0 \\
 & dLLMSlice & \textbf{0.859} & \textbf{1.05} & 11.6 & \textbf{0.505} & \textbf{1.47} & \textbf{6.1} & \textbf{0.1006} & \textbf{7.69} & 36.4 \\
\bottomrule
\end{tabular}
\end{table*}

%% file: tables/tab_l40s.tex
\begin{table}[t]
\centering
\footnotesize
\setlength{\tabcolsep}{3.2pt}
\caption{Serving capacity at 80\% SLO attainment and
goodput at the indicated request rates (req/s) for
LLaDA-8B on L40S, averaged over three seeds.}
\label{tab:l40s}
\begin{tabular}{@{}lrrrrrr@{}}
\toprule
 & \multicolumn{2}{c}{Azure (1.1)}
 & \multicolumn{2}{c}{LongBench QA (0.72)}
 & \multicolumn{2}{c}{arXiv (0.15)} \\
\cmidrule(lr){2-3}
\cmidrule(lr){4-5}
\cmidrule(lr){6-7}
System & Cap. & Goodput & Cap. & Goodput & Cap. & Goodput \\
\midrule
Sangam & 0.777 & 0.678 & 0.382 & 0.306 & 0.0854 & 0.0764 \\
Sangam-WA & 0.765 & 0.645 & 0.387 & 0.333 & 0.0825 & 0.0753 \\
\sys{} & \textbf{0.904} & \textbf{0.778}
       & \textbf{0.498} & \textbf{0.424}
       & \textbf{0.0899} & \textbf{0.0840} \\
\bottomrule
\end{tabular}
\end{table}

%% file: sections/7-related-work.tex
\section{Related Work}
\label{sec:related}

\noindent\textbf{dLLM inference acceleration.}
Fast-dLLM introduces block-wise approximate KV caching,
establishing the recurring Refresh--Reuse execution
pattern~\cite{wu2026fast}. Subsequent techniques,
including dKV-Cache~\cite{ma2025dkv},
dLLM-Cache~\cite{liu2026dllmcache}, and
Elastic-Cache~\cite{nguyen2026attention}, reduce
recomputation through selective or adaptive cache
updates. These methods change the computation
performed during inference, whereas \sys{} schedules
the Refresh and Reuse operations of concurrent
requests on a shared GPU without changing the
underlying caching method.

\noindent\textbf{dLLM serving.}
dLLM-Serve addresses memory overhead and coordinates
heterogeneous inference phases through phase-multiplexed
scheduling~\cite{fan2026dllm}. Sangam adapts temporal
sharing to cached dLLMs, admitting whole Refreshes
under a deficit token budget while prioritizing
ongoing Reuse execution~\cite{kedia2026sangam}.
Both systems coordinate Refresh and Reuse in time
and treat each Refresh as an indivisible scheduling
unit. Consequently, protecting Reuse delays Refresh
admission, while admitting Refreshes stalls Reuse
steps (\S\ref{sec:motivation:interference}).
BlockServe explores block-granular offline
scheduling~\cite{zhu2026blockserve}, while TeDiServe
optimizes SLO attainment through decoding and
resource-management decisions~\cite{chang2026dilaserve}.

\noindent\textbf{Spatial sharing and layer-level preemption.}
MuxWise~\cite{chen2026muxwise} executes AR prefill
and decode concurrently on disjoint SM sets using
CUDA Green Contexts. It executes prefill layer-wise,
supports SM reallocation during prefill, and allows
short prefills to preempt long ones subject to TTFT
constraints.
Bullet~\cite{lin2026bullet} dynamically reallocates
SMs between prefill and decode at prefill-layer-group
boundaries.
semi-PD~\cite{hong2025semipd},
DuetServe~\cite{gao2026duetserve}, and
Nexus~\cite{shi2025nexus} also partition GPU resources
between prefill and decode.
Laser~\cite{liao2026laser} decomposes serving iterations
into layer-level operations to accommodate heterogeneous
SLOs.
Layered Prefill~\cite{lee2026layeredprefill} interleaves
prefill layer groups with decoding to reduce redundant
expert-weight loads in MoE models.
FlowPrefill~\cite{hsieh2026flowprefill} and
ConServe~\cite{qiao2024conserve} also explore fine-grained
execution and preemption.
\sys{} builds on these mechanisms but addresses
three properties of cached dLLM serving that
change the scheduling problem.

\emph{First, the expensive phase recurs.}
Unlike an AR request that completes prefill once,
a cached dLLM request repeatedly returns to the
Refresh queue throughout generation.
Each Refresh operates over the full context,
while the number of future Refreshes depends on
the remaining generation length.
Prioritizing requests by the cost of their current
Refresh alone can overlook their subsequent
computation. \sys{} prioritizes waiting and
suspended Refreshes using estimated remaining
work across output blocks
(Equation~\ref{eq:remaining-work}) and accounts
for delays accumulated across blocks.

\emph{Second, resource allocation affects progress
across successive output blocks.}
MuxWise selects the concurrent SM allocation online
to satisfy decode latency requirements while
maximizing prefill throughput.
In cached dLLM serving, Refresh and Reuse are
repeatedly executed by the same request, so
resource allocation affects both its current
execution and its progress toward subsequent blocks.
Rather than continuously adjusting the concurrent
SM allocation, \sys{} maintains an offline-selected
partition and allows either phase to reclaim idle
SMs. We examine the effectiveness of this design
under recurring Refresh--Reuse execution
(\S\ref{sec:eval:ablation}).

\emph{Third, bidirectional attention constrains
execution granularity.}
Unlike AR prefill, a full-context Refresh cannot
be divided into independently executable token
chunks. Layer-granular execution therefore provides
a means of interrupting a Refresh without introducing
additional approximations or recomputing completed
layers. \sys{} exploits these boundaries for both
Refresh preemption and SM reallocation
(\S\ref{sec:design:layerrefresh}).

\noindent\textbf{Work-aware scheduling.}
Length-aware AR schedulers approximate shortest-job-first
policies using predicted output lengths or learned
rankings~\cite{fu2024ltr,shahout2025trail}.
Concurrent studies, DWISE~\cite{li2026dwise} and
Denoising Surface~\cite{zheng2026denoisingsurface},
model and predict denoising workloads to improve
request scheduling.
Neither addresses spatial SM partitioning or
preemption within a Refresh.
In contrast, \sys{} targets phase-level execution
through spatial isolation and layer-granular Refresh
preemption, using a lightweight remaining-work
estimate derived from the prompt length and maximum
generation budget.

%% file: sections/8-limitation.tex
\section{Limitations}
\label{sec:limitations}

\sys{} targets cached dLLM serving workloads where recurring
Refresh operations overlap with Reuse execution.
Its benefits diminish under light load or when requests
are dominated by their own Refresh computation.
Although spatial isolation reduces Refresh-induced
Reuse stalls, it may increase Refresh execution time
and does not guarantee lower tail latency for every
workload.

Our evaluation covers two dLLMs on the A100 and
LLaDA-8B on the L40S, with three workloads and
Poisson request arrivals. Our implementation relies on
NVIDIA-specific CUDA Green Contexts. Resource savings
are inferred from serving capacity rather than measured
energy or hardware utilization. Extending LayerRefresh
to tensor-parallel execution requires coordinating
layer-boundary suspension across ranks. Multi-GPU
deployments and bursty arrivals remain future work.

The concurrent SM partition is calibrated offline
and may require recalibration when workload
characteristics change substantially.
Furthermore, wait-based priority promotion mitigates
starvation but does not provide a strict waiting-time
bound for long requests.

%% file: sections/9-conclusion.tex
\section{Conclusion}
\label{sec:conclusion}

We presented \sys{}, a cached dLLM serving system that
combines elastic SM partitioning, layer-granular Refresh
execution, and work-aware scheduling to mitigate
interference between recurring Refresh and Reuse operations.
Across two dLLMs on the A100, \sys{} increases serving
capacity by 7--30\% and improves goodput by up to 45\%
over Sangam, with capacity gains of 5--30\% for LLaDA-8B
on the L40S.
The largest benefits occur when Refresh--Reuse interference
is substantial, whereas work-aware scheduling accounts
for most of the capacity gain on LongBench QA on the A100.
For HPC facilities, these results show that phase-aware
GPU resource management can reduce the number of GPUs
required to sustain a given inference load by up to 23\%,
assuming linear scaling across independent serving replicas.